\documentclass[10pt,conference]{IEEEtran}
\IEEEoverridecommandlockouts

\usepackage{kotex}

\usepackage{cite}
\usepackage{textcomp}

\usepackage{graphicx}
\usepackage{url}

\usepackage{booktabs}
\usepackage{pgfplotstable} % ACM Not allowed
\usepackage{colortbl}
\usepackage{multirow}

\usepackage{paralist}

\usepackage{amsmath,amssymb,amsfonts}

\usepackage[linesnumbered, ruled, vlined]{algorithm2e}
\SetAlFnt{\small}
\SetAlCapFnt{\small}
\SetAlCapNameFnt{\small}
\SetKwRepeat{Do}{do}{while}

\usepackage{amsthm}
\newtheoremstyle{custom}
  {0pt}   % ABOVESPACE
  {-3pt}   % BELOWSPACE
  {\normalfont}  % BODYFONT
  {0pt}       % INDENT (empty value is the same as 0pt)
  {\bfseries} % HEADFONT
  {.}         % HEADPUNCT
  {5pt plus 1pt minus 1pt} % HEADSPACE
  {}
\theoremstyle{custom}

\usepackage{framed}

\usepackage{xcolor}
\usepackage{listings}
\definecolor{codegreen}{rgb}{0,0.6,0}
\definecolor{codegray}{rgb}{0.5,0.5,0.5}
\definecolor{codepurple}{rgb}{0.58,0,0.82}
\definecolor{backcolour}{rgb}{0.95,0.95,0.92}
\lstdefinestyle{mystyle}{
    backgroundcolor=\color{backcolour},   
    commentstyle=\color{codegreen},
    keywordstyle=\color{magenta},
    numberstyle=\tiny\color{codegray},
    stringstyle=\color{codepurple},
    basicstyle=\ttfamily\footnotesize,
    breakatwhitespace=false,         
    breaklines=true,                 
    captionpos=b,                    
    keepspaces=true,                 
    numbers=none,                    
    showspaces=false,                
    showstringspaces=false,
    showtabs=false,                  
    tabsize=2,
    frame=single,
    framesep=2pt,
    boxpos=c
}
\usepackage{tcolorbox}  % ACM Not allowed

\usepackage{setspace}

\usepackage{multicol}  % ACM Not allowed
\usepackage{subfigure}

\def\BibTeX{{\rm B\kern-.05em{\sc i\kern-.025em b}\kern-.08em
    T\kern-.1667em\lower.7ex\hbox{E}\kern-.125emX}}

\newcommand{\nFamilies}{220}
\newcommand{\nCBase}{419}
\newcommand{\nFailWin}{231}
\newcommand{\nLaneWin}{163}
\newcommand{\nCollisionWin}{51}
\newcommand{\nRedLightWin}{17}
\newcommand{\nStaticExcluded}{21}
\newcommand{\nNominalWin}{3{,}702}
\newcommand{\nRedArtefact}{3}
\newcommand{\RqTwoSubtotalInteractionN}{46}
\newcommand{\RqTwoDecisionOmissionN}{19}
\newcommand{\rqOneNominalTrajectory}{0.20}
\newcommand{\rqOneLaneTrajectory}{0.22}
\newcommand{\rqOneCollisionTrajectory}{0.64}
\newcommand{\rqOneRedLightTrajectory}{0.87}
\newcommand{\rqOneRedLightTrajectoryHi}{1.26}
\newcommand{\rqOneNominalControl}{0.51}
\newcommand{\rqOneCollisionControl}{0.72}
\newcommand{\rqOneCollisionWaypoint}{0.33}
\newcommand{\statusHbvsPNominalShare}{0.57}
\newcommand{\statusSPNominalShare}{0.40}
\newcommand{\statusHbvsPInteractionShare}{0.11}
\newcommand{\statusHbvsMInteractionShare}{0.54}
\newcommand{\statusScnPInteractionShare}{0.39}
\newcommand{\statusHbvsULaneShare}{0.53}
\newcommand{\statusHbvsFLaneShare}{0.34}
\newcommand{\gapHbvsInteraction}{0.46}
\newcommand{\selRiskHbvsAllPct}{0.24}
\newcommand{\selRiskScnAllPct}{1.73}
\newcommand{\statusFailShareHbvsPPct}{0.24}
\newcommand{\statusFailShareHbvsMPct}{3.24}
\newcommand{\statusFailShareHbvsFPct}{30.81}
\newcommand{\statusFailShareHbvsUPct}{48.45}
\newcommand{\baseRatePct}{5.34}
\newcommand{\statusFailShareHbvsPExecPct}{5.08}
\newcommand{\baseRateExecPct}{52.64}
\newcommand{\cutStatusHbvsULane}{0.38}
\newcommand{\decisiveTestedN}{39}
\newcommand{\decisiveTestedWrong}{27}
\newcommand{\decisiveTestedMisread}{11}
\newcommand{\decisiveTestedUnseen}{12}
\newcommand{\decisiveTestedLightMissed}{4}
\newcommand{\decisiveTestedValueRight}{0}
\newcommand{\decisiveMN}{25}
\newcommand{\decisiveMWrong}{18}
\newcommand{\decisiveAltAllValueRight}{5}
\newcommand{\decisiveAltTestedWrong}{22}
\newcommand{\judgeExtNetwork}{18}
\newcommand{\nDropWin}{10}

\newcommand{\includefig}[2][\columnwidth]{\includegraphics[width=#1]{results/#2.png}}

\begin{document}

\title{Runtime Test Adequacy for ML-Enabled Systems in Test-Based Behavior Vector Spaces}

\author{\IEEEauthorblockN{Eunho Cho}
\IEEEauthorblockA{
% \textit{School of Computing} \\
\textit{KAIST}\\
Daejeon, Korea \\
ehcho@kaist.ac.kr}
\and
\IEEEauthorblockN{Donghwan Shin}
\IEEEauthorblockA{
% \textit{School of Computer Science} \\
\textit{University of Sheffield}\\
Sheffield, UK \\
d.shin@sheffield.ac.uk}
\and
\IEEEauthorblockN{In-Young Ko}
\IEEEauthorblockA{
% \textit{School of Computing} \\
\textit{KAIST}\\
Daejeon, Korea \\
iko@kaist.ac.kr}
}

\maketitle

\begin{abstract}
Machine learning~(ML)-enabled systems such as autonomous driving systems~(ADSs) are tested largely in simulation, but no test suite covers every situation, so in operation the system meets situations that its tests never reached. A safety case must trace its evidence, so operation needs runtime test adequacy, the adequacy of the test suite for the situation the system is in. Existing coverage criteria measure the whole suite, or they measure the current input against training data or prior inputs, so none tells how the tests near the current situation ended. We build a test-based behavior vector space from hidden states~(HBVS), whose points are the states that the suite executed with their test outcomes, and judge each operational window as untested, tested-passing, tested-mixed, or tested-failing. On the InterFuser ADS in CARLA, windows judged tested-passing failed at \selRiskHbvsAllPct{}\,\% against a base rate of \baseRatePct{}\,\%, and lane departures were mostly judged untested. Interaction failures stayed tested-mixed, and \decisiveTestedWrong{} of the \decisiveTestedN{} tested ones ran with a perception value wrong for the ego. We plan a space that separates failures by combining the hidden state with information absent from it, and tests that target untested and tested-mixed situations.
\end{abstract}


\section{Introduction}
\label{sec:intro}
For safety-critical machine learning~(ML)-enabled systems such as autonomous driving systems~(ADSs), whether a system has been tested enough is central to the safety argument, and the safety of the intended functionality~(SOTIF) standard requires showing that the area of unknown hazardous scenarios has been reduced~\cite{iso21448}. ADSs are tested largely in simulation, where scenario generators find many failures~\cite{tian2018deeptest,cheng2023behavexplor}, but no test suite covers every situation~\cite{kalra2016driving,koopman2016challenges}, and even within its operational design domain~(ODD), the system meets situations that the suite never reached~\cite{iso34503}. A safety case links each claim to traceable evidence~\cite{kelly2004goal}, and safety standards require monitoring in operation whether the system stays within the conditions of its safety argument~\cite{iso21448,ul4600,denney2015dynamic}. Tests are evidence only for the situations they reached, so operation needs \emph{runtime test adequacy}, the adequacy of the test suite for the situation the system is in.

Existing criteria do not provide it. Neuron coverage~(NC) counts activated neurons~\cite{pei2017deepxplore} but is only weakly correlated with fault detection or model quality~\cite{harel2020neuron,yan2020correlations}, and suite-level criteria such as miles driven~\cite{kalra2016driving}, scenario coverage, NC, and spatial semantic scene coverage~(S3C)~\cite{woodlief2024s3c} speak of the whole suite. Surprise adequacy~(SA)~\cite{kim2019guiding}, activation monitors~\cite{cheng2019runtime,henzinger2020outside}, and Deep k-NN~\cite{papernot2018deep} judge the current input against the training data, and TensorFuzz~\cite{odena2019tensorfuzz} against prior inputs. None tells how the tests near the current situation ended.

Hidden states carry what the ML component computed at every tick, but those of an ADS can have tens of thousands of dimensions, where nearness loses contrast~\cite{beyer1999nearest}, and the training objective is not aligned with closed-loop failures~\cite{haq2021can}. A behavior vector space~(BVS) represents each moment of an execution as a vector~\cite{cho2026towards}. We define a \emph{test-based BVS} as a BVS whose points are the states that the test suite executed, each with its test outcome, and whose goal is a geometry in which states whose tests ended alike lie near each other, and a hidden-state BVS~(HBVS) as one built from hidden states. Reading the outcomes of nearby tested states, it gives each operational window a \emph{test status}, untested, tested-passing, tested-mixed, or tested-failing. We analyze what the HBVS achieves and where it falls short with principal component analysis and random projection as candidate projections.

On the InterFuser ADS~\cite{shao2023safety} in CARLA~\cite{dosovitskiy2017carla}, windows judged tested-passing failed at \selRiskHbvsAllPct{}\,\% against a base rate of \baseRatePct{}\,\%, lane departures were mostly untested, and interaction failures were mostly tested-mixed. The contributions are as follows.

\begin{itemize}[-]
	\item \textbf{Test status for runtime test adequacy.} We judge each operational window by the outcomes of nearby tested states in a test-based BVS as untested, tested-passing, tested-mixed, or tested-failing.
	\item \textbf{Comparison with six coverage criteria.} Under the same rule, the criteria accepted most windows or rejected most, whereas the HBVS separated passing windows from failures.
	% \item \textbf{Finding and plan.} A tested behavior can still run with a wrong perception value, which motivates a BVS construction that resolves tested-mixed windows and tests that target untested and tested-mixed ones.
\end{itemize}

\section{Test Status in a Behavior Vector Space}
\label{sec:concept}

\begin{figure}[ht]
\centering
\includefig[0.4\textwidth]{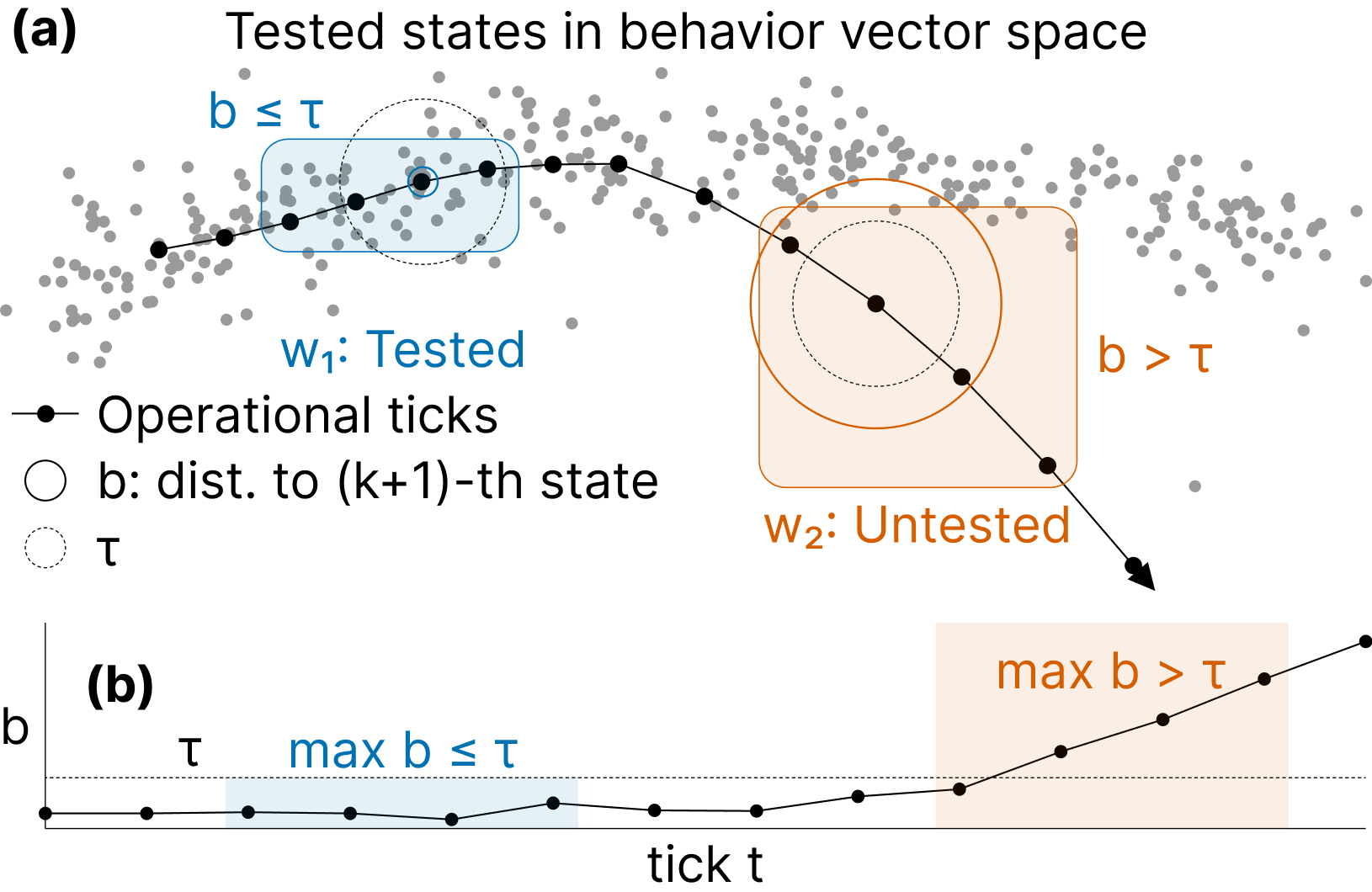}
\caption{Test-status reading in the HBVS. (a)~Gray points are tested states and black points the ticks of an execution in operation. The solid circle has radius $b$, the distance to the $(k{+}1)$-th nearest tested state, and the dotted circle radius $\tau$. Window $w_1$ with $b \le \tau$ is tested, and $w_2$ with $b > \tau$ is untested. (b)~$b$ of the same ticks over time.}
\label{fig:concept}
\vspace{-3mm}
\end{figure}

\textbf{Test-based BVS.} A BVS represents what a system processes at each moment of an execution as a vector, so that executions become sets of points compared by distance~\cite{cho2026towards}. A test suite $\mathit{TS}$ is a set of scenario executions, each a sequence of ticks $t$, the fixed time steps of the simulator. A test-based BVS takes as its points the states that $\mathit{TS}$ executed, each with its test outcome, and its goal is a geometry, a projection and a distance, under which states whose tests ended alike lie near each other. Its memory $M(\mathit{TS})$ holds the behavior vectors of all ticks of all executions in $\mathit{TS}$, up to the failure in failing executions, and marks the ticks within the 3\,s before a failure as \emph{failure states}.

\textbf{HBVS.} The HBVS builds a test-based BVS from the hidden state $h_t$ of a layer from which the system computes its outputs. We normalize every $h_t$ with the mean and the median absolute deviation of the test suite and map it with a linear projection $B$, the candidate for the geometry, to $z_t = B^\top \tilde{h}_t \in \mathbb{R}^K$.

\textbf{The score $b$.} The score of a state $z$ is $b(z; M) = d_{(k+1)}(z, M)$, its distance to the $(k{+}1)$-th nearest state in $M$ with $k = 50$, so a single tested state that happens to lie close does not make $z$ tested.

\textbf{Test status.} Because a failure unfolds over time, the status reading judges per window, a fixed-length span of ticks, and gives it one of four test statuses, \emph{untested}~(U), \emph{tested-passing}~(P), \emph{tested-mixed}~(M), or \emph{tested-failing}~(F). A window $w$ is untested when $\max_{t \in w} b(z_t; M) > \tau$, as $w_2$ in Fig.~\ref{fig:concept}. We set $\tau$ as the 0.95 quantile of the window maxima of $b$ over the passing windows of the suite, each scenario scored by the memory of the others. A tested window is read through the neighborhood of each tick, its $k{+}1 = 51$ nearest tested states. It is tested-passing if no neighborhood holds a failure state, tested-mixed if some does, and tested-failing if at some tick at least half of the neighborhood are failure states, checked in the order U, F, M, P. As fault localization reads program elements with the passing and failing tests that executed them~\cite{jones2002visualization}, the test status reads tested states with how their executions ended.

% \textbf{Evaluation as selective classification.} Accepting the windows judged tested-passing and deferring the rest is selective classification~\cite{geifman2017selective}, whose coverage we call \emph{acceptance}, the share of windows judged tested-passing, and whose \emph{selective risk} is the share of failing windows among them. A useful test status accepts many passing windows at a selective risk far below the base rate.

\section{Experiment Design}
\label{sec:design}

\textbf{Research questions.} We ask three research questions~(RQs). \emph{RQ1. How much closer to a query is the subsequent closed-loop behavior of its nearest tested states than that of random tested states, for each type of window?} We measure the distance ratio for the next-1\,s trajectory and controls, which pass through the controller and the simulator, where 1 means no closer than random. \emph{RQ2. What share of passing windows and of each failure type does the test status accept as tested-passing, at what selective risk, compared with six coverage criteria?} We measure the share of each status, the gap between the tested-passing shares of passing windows and interaction failures, and the selective risk, the failure share among windows accepted as tested-passing~\cite{geifman2017selective}, with paired differences against each criterion. \emph{RQ3. In what share of tested interaction failures was the deciding perception value wrong for the ego, and how does it change with the ground truth of a light?}

\textbf{Subject and data.} InterFuser~\cite{shao2023safety} is an end-to-end ADS whose learned model produces \emph{perception outputs}, the traffic-map and traffic-light probabilities, and planned waypoints, which a hand-written controller turns into control commands. Our hidden state is the last decoder layer output that all output heads read, with $D = 105{,}216$ dimensions, recorded every 50\,ms. We executed \nFamilies{} random scenarios twice each in CARLA~0.9.15~\cite{dosovitskiy2017carla} on Town01 and Town02, which gave \nCBase{} usable executions with \nFailWin{} failures, \nLaneWin{} lane departures, \nCollisionWin{} collisions, and \nRedLightWin{} red-light violations, excluding \nRedArtefact{} violations of a standing ego. A failure window covers the 3\,s before a failure, timed from the onset for lane departures, and passing windows are non-overlapping 3\,s windows of passing executions.

\textbf{Two candidate projections.} We evaluate two candidates for $B$ with $K = 32$, neither reading outcome labels. Random-$z$, a Gaussian matrix with orthonormalized columns that approximately preserves distances~\cite{johnson1984extensions}, serves as a reference, with the median over five seeds. PCA-$z$, our default, uses the leading components of a principal component analysis~(PCA) fit on reruns and variants of failed scenarios of the test suite, which end in failure or success from nearly identical situations, so its components follow where outcomes diverge.

\textbf{Failure types and deciding values.} We separate lane departures from \emph{interaction failures}, collisions with a vehicle or pedestrian and red-light violations. The \emph{deciding value} of an interaction failure is the perception output about its target that last crossed a controller threshold before the failure, the red or yellow light probability at 0.3 or the existence probability of the partner's box at 0.4. A failure is \emph{ego standing} if the ego stood still in its last 1\,s while the partner moved, \emph{light missed} if the light output never crossed its threshold, \emph{misread} if the deciding value disagreed with the ground truth while the target lay in a camera or LiDAR input, \emph{unseen} if it disagreed with a target in no input, \emph{value right} if it agreed, and \emph{undecided} if the ground truth was not logged. The ground truth of a light is the one governing the ego lane, and a sensitivity check takes the light visible in the input. Collisions without a recorded object position, \nStaticExcluded{} with static objects and one with a pedestrian, are left out.

\textbf{Test suites.} In each of five folds, four folds of scenario families, a scenario with its reruns and variants, form the test suite, which fits the normalization and the PCA, builds the memory, and sets $\tau$, and the remaining fold serves as operation, with \nNominalWin{} passing windows, \RqTwoSubtotalInteractionN{} interaction failures, and \nLaneWin{} lane departures. The 95\,\% confidence intervals~(CIs) come from 2,000 bootstrap resamples of families.

\textbf{Compared coverage criteria.} Every criterion reads the same tested executions and windows and, except S3C, calibrates its threshold to 5\,\% untested passing windows. Scenario coverage takes as the neighborhood the executions of the nearest suite scenario by the Gower distance of parameters. S3C~\cite{woodlief2024s3c}, run with its public code, marks a window whose scene graph is absent from the memory as untested, with the tested states of the same scene graph as the neighborhood. Output and ADS-state coverage apply the score and neighborhood of the HBVS to the model outputs and to the speed, acceleration, and angular velocity. Neuron boundary coverage~(NBC)~\cite{ma2018deepgauge} has no neighborhood, so it merges M and F into F and judges a window tested-passing when it stays within neuron ranges computed without failure states. TensorFuzz~\cite{odena2019tensorfuzz}, with its original corpus updater on the model outputs, counts a tick as new beyond a bound $L$ from the nearest corpus element, its single neighbor, so M cannot occur. Its default $L = 1.0$ marks every window untested, so we calibrate $L$ as well.

\section{Preliminary Results}
\label{sec:results}

\subsection{RQ1: How Much Closer Is the Behavior of the Nearest Tested States?}
\label{subsec:rq1}

\begin{figure}[t]
\centering
\includefig[0.35\textwidth]{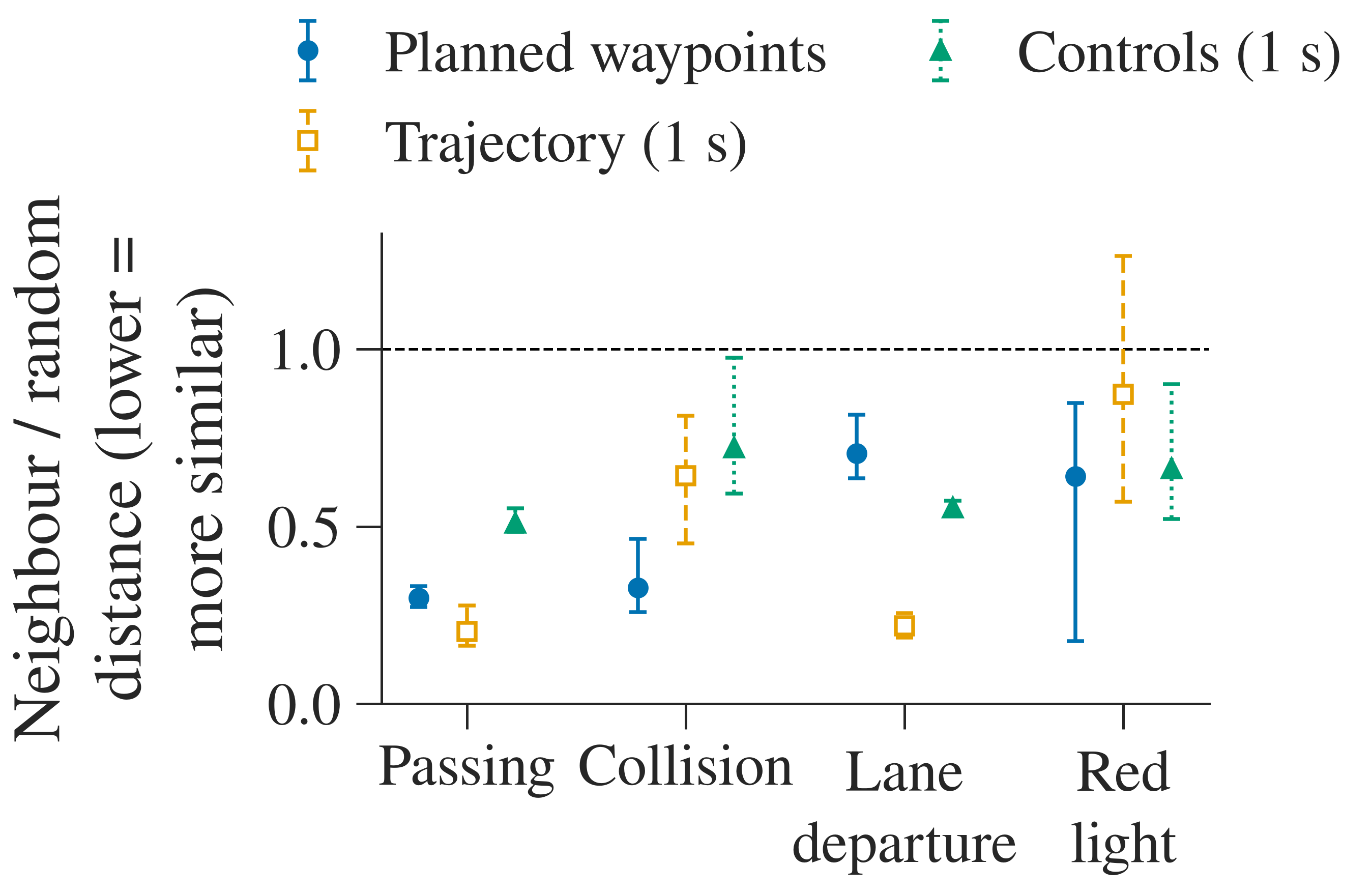}
\caption{Distance in subsequent behavior between a query and its 50 nearest tested states, divided by that for 50 random tested states~(window median, 95\,\% CI). The dashed line marks the random level.
% planned waypoints at the same tick~(filled circles), next-1\,s trajectory~(open squares), and next-1\,s controls~(triangles), with the random level dashed.
}
\label{fig:rq1}
\vspace{-5mm}
\end{figure}

In Fig.~\ref{fig:rq1}, for passing windows and lane departures, the nearest tested states drove the next second much like the query, at \rqOneNominalTrajectory{} and \rqOneLaneTrajectory{} of the trajectory distance of random states. For collisions and red-light violations, the ratios were \rqOneCollisionTrajectory{} and \rqOneRedLightTrajectory{}, and the CI of the latter reached \rqOneRedLightTrajectoryHi{}, above the random level. The control ratios showed the same contrast, \rqOneNominalControl{} for passing windows against \rqOneCollisionControl{} for collisions with disjoint CIs, and Random-$z$ and the raw hidden state gave the same pattern. For collisions, the planned waypoints at the same tick were close at \rqOneCollisionWaypoint{}, so the nearest tested states planned alike but went on differently in the closed loop.

\begin{tcolorbox}
\textbf{The answer to RQ1 is that nearness in the HBVS indicated the subsequent behavior of passing windows and lane departures but only weakly that of interaction failures.}
\end{tcolorbox}

\subsection{RQ2: What Share Does the Test Status Accept as Tested-Passing, and at What Risk?}
\label{subsec:rq2}

\begin{table}[t]
\caption{Percent of windows in each test status per failure type and for passing windows of operation scenarios. NBC and TensorFuzz have no M.}
\label{tab:rq2}
\centering
\footnotesize
\setlength{\tabcolsep}{2.4pt}
\pgfplotstableread[col sep=comma]{results/table1_rq2.csv}\tabRqTwo
\pgfplotstabletypeset[
    string type,
    every head row/.style={
        before row={\toprule & \multicolumn{4}{c}{Interaction~(\RqTwoSubtotalInteractionN)} & \multicolumn{4}{c}{Lane departure~(\nLaneWin)} & \multicolumn{4}{c}{Passing~(\nNominalWin)} \\ \cmidrule(lr){2-5}\cmidrule(lr){6-9}\cmidrule(lr){10-13}},
        after row=\midrule},
    every last row/.style={after row=\bottomrule},
    columns/criterion/.style={column name=Criterion, column type={@{}l}},
    columns/iP/.style={column name=\textbf{P}, column type=r, postproc cell content/.append style={/pgfplots/table/@cell content/.add={\bfseries}{}}},
    columns/iM/.style={column name=M, column type=r},
    columns/iF/.style={column name=F, column type=r},
    columns/iU/.style={column name=U, column type=r},
    columns/lP/.style={column name=\textbf{P}, column type=r, postproc cell content/.append style={/pgfplots/table/@cell content/.add={\bfseries}{}}},
    columns/lM/.style={column name=M, column type=r},
    columns/lF/.style={column name=F, column type=r},
    columns/lU/.style={column name=U, column type=r},
    columns/nP/.style={column name=\textbf{P}, column type=r, postproc cell content/.append style={/pgfplots/table/@cell content/.add={\bfseries}{}}},
    columns/nM/.style={column name=M, column type=r},
    columns/nF/.style={column name=F, column type=r},
    columns/nU/.style={column name=U, column type={r@{}}},
]{\tabRqTwo}
\vspace{-3mm}
\end{table}

\begin{figure}[t]
    \centering
    \includefig[0.4\textwidth]{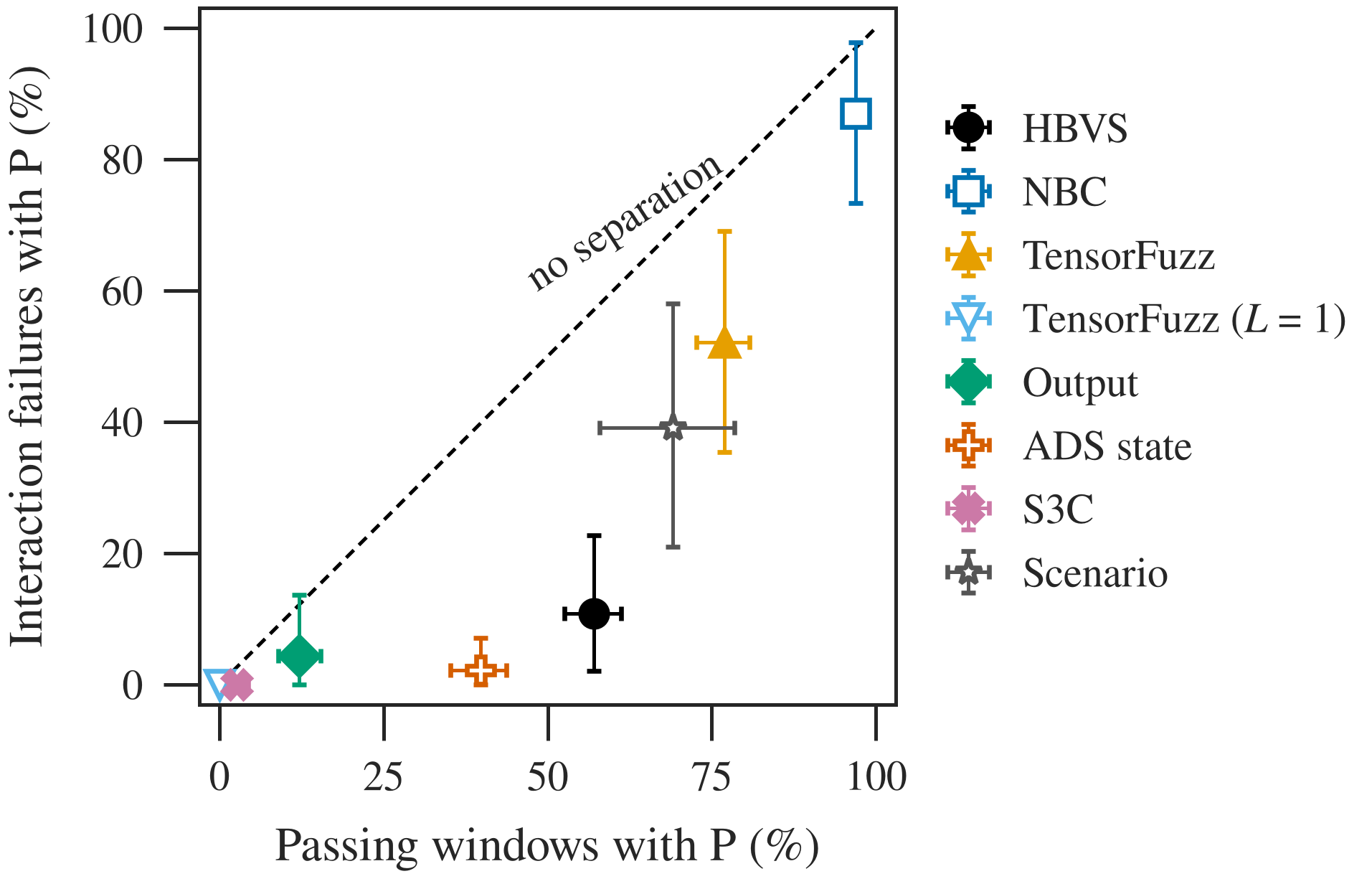}
    \caption{Passing windows and interaction failures accepted as tested-passing (95\,\% CI). The dashed diagonal marks no separation.}
    \label{fig:tradeoff}
    \vspace{-5mm}
\end{figure}

In Table~\ref{tab:rq2} and Fig.~\ref{fig:tradeoff}, coverage criteria tended toward one of two extremes. NBC, TensorFuzz, and scenario coverage accepted most passing windows as tested-passing but also many interaction failures, whereas output, ADS-state, and S3C coverage accepted few of either. The HBVS accepted \statusHbvsPNominalShare{} of passing windows and \statusHbvsPInteractionShare{} of interaction failures, a gap of \gapHbvsInteraction{} wider than those of NBC, TensorFuzz, output, and S3C coverage, with paired CIs above zero. The two criteria with comparable gaps lost elsewhere, as ADS-state coverage accepted fewer passing windows, \statusSPNominalShare{}, and scenario coverage more interaction failures, \statusScnPInteractionShare{}. Windows that scenario coverage accepted failed at \selRiskScnAllPct{}\,\%, against \selRiskHbvsAllPct{}\,\% for the HBVS, and across the statuses of the HBVS the failure share rose from \statusFailShareHbvsPPct{}\,\% in P through \statusFailShareHbvsMPct{}\,\% in M and \statusFailShareHbvsFPct{}\,\% in F to \statusFailShareHbvsUPct{}\,\% in U, against a base rate of \baseRatePct{}\,\%.

Lane departures were mostly untested, \statusHbvsULaneShare{} of them, none was tested-passing, and \statusHbvsFLaneShare{} were tested-failing, as the suite already held similar departures. The paired difference in the untested share was above zero against every criterion but TensorFuzz. Interaction failures were mostly tested-mixed, \statusHbvsMInteractionShare{} of them, as RQ1 anticipated.

\begin{tcolorbox}
\textbf{The answer to RQ2 is that the test status separated outcomes rather than accepting or rejecting most windows.} Tested-passing windows failed at about 1/20 of the base rate, and lane departures were mostly untested.
\end{tcolorbox}

\subsection{RQ3: How Often Was the Deciding Value Wrong in Tested Interaction Failures?}
\label{subsec:rq3}

\begin{figure}[t]
    \centering
    \includefig[0.4\textwidth]{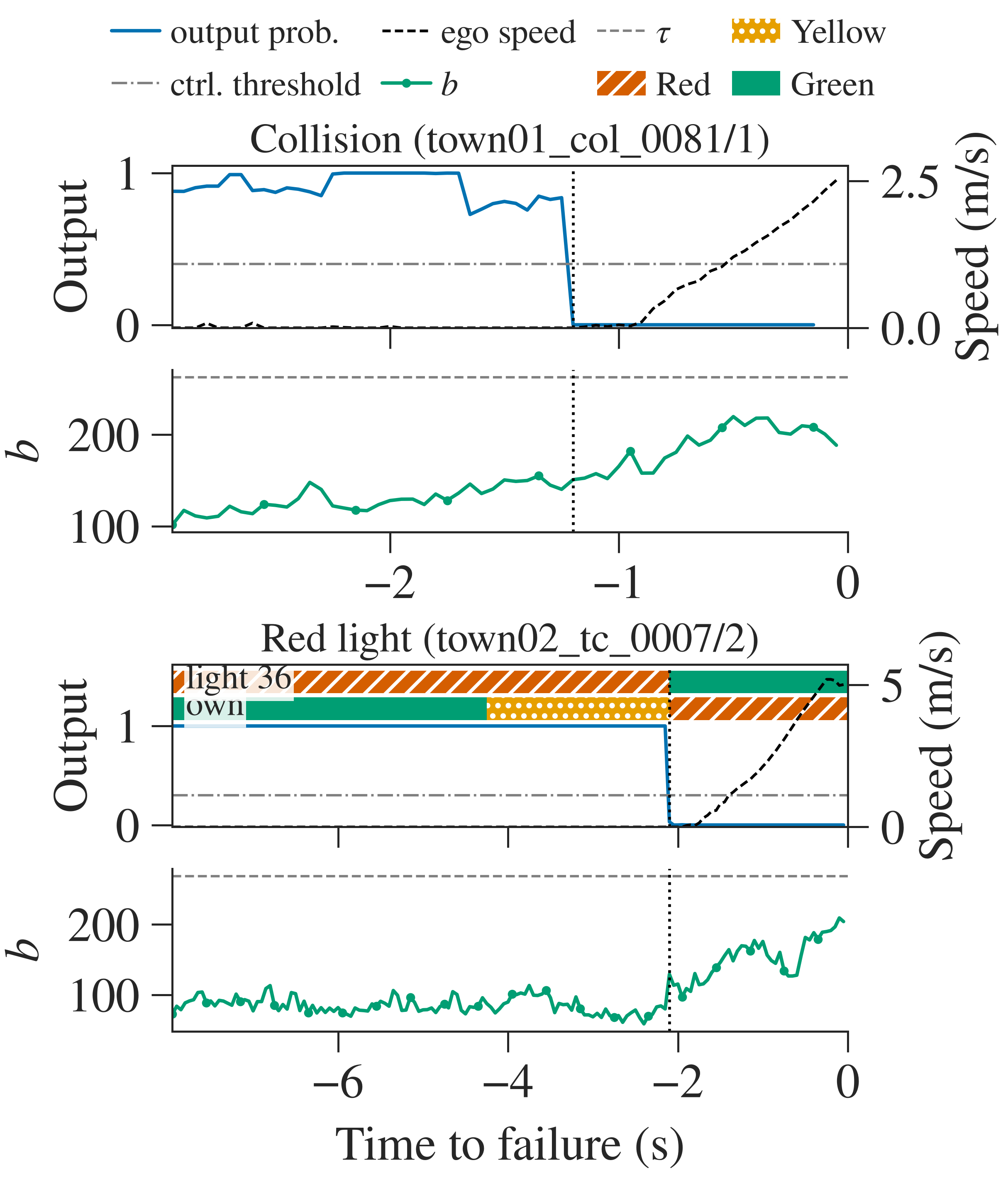}
    \caption{A collision~(top), judged tested-passing, and a red-light violation~(bottom), judged tested-failing. Upper rows show the perception output and the ego speed, lower rows $b$ and $\tau$, and the dotted line marks the threshold crossing. Bands show the ego's own light and light 36.}
    \label{fig:rq3}
    \vspace{-5mm}
\end{figure}

Among the tested interaction failures, the deciding value was wrong for the ego in \decisiveTestedWrong{} of \decisiveTestedN{}, with \decisiveTestedMisread{} misread, \decisiveTestedUnseen{} unseen, and \decisiveTestedLightMissed{} light missed, and right in \decisiveTestedValueRight{}, including \decisiveMWrong{} of the \decisiveMN{} tested-mixed ones. Of the \RqTwoDecisionOmissionN{} failures in which the hazard was perceived and the plan stayed nominal, \judgeExtNetwork{} began just after a perception output crossed a controller threshold, and $b$ stayed below $\tau$ in all \nDropWin{} windows in which the ego restarted after an output drop. In the collision of Fig.~\ref{fig:rq3}, the existence probability of a pedestrian seen by the right camera fell to nearly zero and the ego started moving. In the red-light violation, the ego's own light lay outside every input, and the light output matched another light. With the visible light as the ground truth, \decisiveAltAllValueRight{} such violations turn into value right, and \decisiveAltTestedWrong{} of the \decisiveTestedN{} tested failures remain wrong.

\begin{tcolorbox}
\textbf{The answer to RQ3 is that the deciding perception value was wrong for the ego in most tested interaction failures, so a tested behavior can still run with a wrong perception value.}
\end{tcolorbox}

\subsection{Threats to Validity}
\label{subsec:threats}

\textbf{Internal validity.} Without the last 0.5\,s before a failure, \cutStatusHbvsULane{} of lane departures were untested, so the contrast between the failure types held. A failing execution gives one window and a passing one about 20, and counting executions equally changed the levels, to \statusFailShareHbvsPExecPct{}\,\% for tested-passing windows against \baseRateExecPct{}\,\%, but not the order. S3C omits light and sign nodes, as adding them made its scene-graph extraction fail on most ticks we checked.

\textbf{External validity.} We studied one ADS, one layer, one simulator, and one scenario generator. The wrong-value finding rests on a controller that reads perception outputs against thresholds, and the \RqTwoSubtotalInteractionN{} interaction failures yield wide CIs.

\section{Related Work}
\label{sec:related}
Among test adequacy criteria for deep neural networks, DeepGauge~\cite{ma2018deepgauge} counts the ranges of individual neurons, and DeepHyperion~\cite{zohdinasab2021deephyperion}, Paracosm~\cite{majumdar2021paracosm}, and BehAVExplor~\cite{cheng2023behavexplor} cover input features, scenario parameters, and behavioral diversity. Surprise adequacy~\cite{kim2019guiding}, activation monitors~\cite{cheng2019runtime,henzinger2020outside}, Deep k-NN~\cite{papernot2018deep}, and nearest-neighbor out-of-distribution detection~\cite{sun2022out} compare a hidden state with the training data, and TensorFuzz~\cite{odena2019tensorfuzz} and S3C~\cite{woodlief2024s3c} count new activations and scene graphs against prior inputs, none with the outcomes of the tests near the current situation. Cho~\cite{cho2026towards} proposed testing in a behavior space and Cho et al.~\cite{cho2026evolution} prioritized regression tests with gradient-based behavior vectors, whereas we attach test outcomes to the points and aim at a geometry in which states with the same outcome lie near each other. Torfah et al.~\cite{torfah2022learning} learn an ODD monitor that predicts specification violations from environment features, and SelfOracle~\cite{stocco2020misbehaviour}, safety-margin forecasting~\cite{sharifi2025system}, and EvoEye~\cite{cheng2026evoeye} predict misbehavior, whereas the test status separates untested places from tested and failing ones and so traces its judgment to test evidence. Metamorphic testing~\cite{tian2018deeptest} and perception error models~\cite{piazzoni2023pem} target the perception value errors found in RQ3 and can serve the tests for tested-mixed windows.

\section{Future Plans}
\label{sec:future}
% The test status lowered the failure rate of tested-passing windows to about 1/20 of the base rate and marked lane departures as untested, but interaction failures stayed tested-mixed and ran with wrong perception values.

To turn these results into a full paper, we plan three directions. First, we will build a new BVS that uses test outcomes to reduce tested-mixed windows and combine it with criteria such as S3C~\cite{woodlief2024s3c} that read information outside the hidden state. Second, we will validate the generalizability of the test status on other ADSs, including TransFuser++ and modular ADSs. Third, we will study a scenario search on this BVS that targets untested and tested-mixed windows, by surrogate-guided search or by replaying and modifying recorded runs as in DT-Drive~\cite{pennada2026dt}.

\section*{Data Availability}
Our replication package~\cite{replication} contains the code, a data sample, and the extracted results for all figures and tables.

\section*{Acknowledgment}
% This work was partly supported by grants funded by the Korea government (MSIT): the IITP-ITRC grant (2026-RS-2020-II201795, 10\%), the IITP grant (RS-2025-02218761, 90\%).
We used OpenAI Codex and Anthropic Claude for the analysis code and Claude for editing, and we designed the study and verified all their output.

\bibliographystyle{IEEEtran}
\bibliography{reference}

\end{document}